\documentclass[conference]{IEEEtran}
\IEEEoverridecommandlockouts

\usepackage{enumitem}
\usepackage{algorithm}
\usepackage[noend]{algpseudocode}
\usepackage{multirow}
\usepackage{graphicx}
\usepackage{comment}
\usepackage{float}
\usepackage{amsthm}
\usepackage{amssymb}
\usepackage{subcaption}
\usepackage{color}
\usepackage{xcolor}
\usepackage{amsmath}
\usepackage{booktabs}
\usepackage{url}
\usepackage{listings}
\usepackage[capitalise]{cleveref}
\usepackage{tikz}
\usetikzlibrary{positioning,arrows.meta,shapes,fit,calc,backgrounds}

\providecommand{\texttimes}{$\times$}

\graphicspath{{figures/}{figs/}}

\newcommand{\soll}{\textsc{CASCO}}

\newcommand{\evalN}{TBD}
\newcommand{\evalGEO}{TBD}
\newcommand{\evalNACCmean}{TBD}
\newcommand{\evalNACCmed}{TBD}
\newcommand{\evalZACgeo}{TBD}
\newcommand{\evalZACmean}{TBD}
\newcommand{\evalZACmed}{TBD}
\newcommand{\evalWINS}{TBD}
\newcommand{\evalLOSSES}{TBD}
\newcommand{\evalMedDt}{TBD}

\newtheorem{theorem}{Theorem}

\def\BibTeX{{\rm B\kern-.05em{\sc i\kern-.025em b}\kern-.08em
    T\kern-.1667em\lower.7ex\hbox{E}\kern-.125emX}}

\begin{document}

\title{CASCO: Communication-Aware Circuit Co-Design Compiler for Zoned Neutral-Atom Architectures}

\author{
\IEEEauthorblockN{
Zefan Du\IEEEauthorrefmark{1},
Panayiotis	Christou\IEEEauthorrefmark{1},
Zhiding Liang\IEEEauthorrefmark{2},
and Ying Mao\IEEEauthorrefmark{1}
}
\IEEEauthorblockA{
\IEEEauthorrefmark{1}Department of Computer and Information Science, Fordham University, Bronx, NY, USA\\
\{zdu19, pc33, ymao41\}@fordham.edu
}
\IEEEauthorblockA{
\IEEEauthorrefmark{2}Department of Computer Science and Engineering, The Chinese University of Hong Kong, Hong Kong, China\\
zliang@cse.cuhk.edu.hk
}
}

\maketitle
\begingroup
\renewcommand{\thefootnote}{}
\footnotetext{\copyright~2026 IEEE. Personal use of this material is permitted. Permission from IEEE must be obtained for all other uses, in any current or future media, including reprinting/republishing this material for advertising or promotional purposes, creating new collective works, for resale or redistribution to servers or lists, or reuse of any copyrighted component of this work in other works.}
\endgroup
\bstctlcite{IEEEexample:BSTcontrol}

\renewcommand{\evalN}{71}
\renewcommand{\evalGEO}{11.0}
\renewcommand{\evalNACCmean}{7.2}
\renewcommand{\evalNACCmed}{0.0}
\renewcommand{\evalZACgeo}{0.0}
\renewcommand{\evalZACmean}{0.0}
\renewcommand{\evalZACmed}{0.0}
\renewcommand{\evalWINS}{15}
\renewcommand{\evalLOSSES}{0}
\renewcommand{\evalMedDt}{$2.6$\,ms}

\begin{abstract}
Neutral-atom quantum computers (NAQCs) partition the atom array into long-lived storage zones and Rydberg-active entanglement zones. On such zoned hardware, atom transfer between zones takes $\sim42\times$ longer than a Rydberg pulse, making movement the dominant compilation cost. Existing zoned compilers optimize placement and movement within the two-qubit dependency layering of the input circuit, but never move a two-qubit gate past a single-qubit operation or rewrite the circuit to expose new parallelism. This leaves cross-layer parallelism unrecoverable downstream. We present CASCO (Communication-Aware Circuit CO-design Compiler), the first NAQC compiler that treats two-qubit gates as logical communication events movable across layers of the gate dependency graph. CASCO couples a closed library of fourteen ZX-calculus rewrites over an extended native basis with a single global objective lex-prioritized on two-qubit depth $D_{2q}$, the Rydberg-stage count. The optimized circuit is then lowered through a zoned backend with multistep atom reuse and interaction-aware placement, together with a QEC frontend for surface-code syndrome rounds. Across all 71 QASMBench circuits, CASCO improves 15 with no regressions, an $11.0\%$ geometric-mean $D_{2q}$ reduction over the in-layer floor that prior zoned compilers match. The gains concentrate on the circuit classes zoned NAQCs are built to run: CASCO eliminates every Rydberg stage on some arithmetic circuits, halves repetition-code syndrome depth, and holds surface-code atom transfers constant at 34 across rounds while input-order cost grows from 76 to 304. Head-to-head, it removes $4\times$ more Rydberg stages than qiskit.transpile L3 (539 versus 132), and against a ZAC-style single-step-reuse baseline it cuts atom movement by up to $95.7\%$ under a shared cost model. Cross-layer gate movement is thus a new optimization axis that composes with existing zoned compilers.
\end{abstract}


\section{Introduction}
\label{sec:intro}

Neutral-atom quantum computers (NAQCs) have emerged as one of the
most promising platforms for scalable quantum
computation~\cite{bluvstein2024logical_proc,nareview2024}. Optical
tweezers now hold thousands of identical, long-coherence atomic
qubits in a single array~\cite{manetsch2024tweezer}, and Rydberg
entangling gates have crossed the surface-code fidelity
threshold~\cite{evered2023high}. Compared with superconducting
processors, whose qubits are wired into fixed
couplings~\cite{kim2023evidence,acharya2024quantum,du2026ccmap,du2025coupler}, and trapped-ion
systems, whose gate and shuttling speeds bound near-term
scale~\cite{moses2023racetrack,palma2026trapped}, NAQCs offer reconfigurable
connectivity through physical atom movement and a qubit count that
grows by adding tweezers rather than wiring. Recent demonstrations
of a 280-qubit logical processor~\cite{bluvstein2024logical_proc},
$448$-atom universal fault-tolerant
primitives~\cite{nafaulttolerant2025}, and below-threshold
multi-round quantum error correction
(QEC)~\cite{atomerasure2025,reichardt2024neutral} position NAQCs as
a leading candidate for early fault tolerance.

Realizing this promise now hinges on the
compiler~\cite{nareview2024,reuse2025}. A NAQC compiler decomposes
the circuit into single-qubit rotations plus the Rydberg CZ, places
atoms in the tweezer array, schedules entangling gates into parallel
Rydberg stages, and routes long-range interactions by physically
transporting atoms with acousto-optic deflectors
(AODs)~\cite{olsq_dpqa2024,atomique2024,qpilot2024,enola2024}. The
field has converged on \emph{zoned} architectures that shield idle
storage qubits from gate
light~\cite{bluvstein2024logical_proc,reuse2025}. On such hardware
every two-qubit gate must be preceded by an inter-zone transfer that
costs more than $42\times$ a Rydberg
pulse~\cite{reuse2025,powermove2024}.
A new generation of zoned compilers (\textsc{ZAC}~\cite{reuse2025},
\textsc{PowerMove}~\cite{powermove2024}, \textsc{ZAP}~\cite{zap2024},
\textsc{IDS}~\cite{ids2025}, and routing-aware
placement~\cite{DasAtom2024})
therefore optimizes placement, atom movement, and reuse, making zoned
NAQC compilation fundamentally a problem of \emph{communication
scheduling}~\cite{kan2024fitcut,du2026dismap,du2026dynamic,kan2026qstep}.

Existing zoned compilers, however, share a structural blind spot.
They fix the two-qubit \emph{dependency} layering of the input and
optimize placement, movement, and reuse only \emph{beneath}
it~\cite{reuse2025,powermove2024,zap2024,ids2025}. Even the
edge-coloring schedulers that exploit commutation reorder only
mutually commuting two-qubit gates~\cite{enola2024}, never moving one
past an intervening single-qubit operation and never rewriting the
circuit to expose new parallelism. When
two-qubit gates are serialized by intervening single-qubit
operations or by sequentially written commuting diagonal gates, that
latent parallelism is unrecoverable downstream: on the
quantum-assembly (QASM) circuits of
QASMBench~\cite{qasmbench2022}, cross-layer reordering saves $53\%$
of the Rydberg stages on \texttt{qpe\_n9} and $83\%$ on
\texttt{multiplier\_n15}. The gap is
sharpest for QEC, the very workload
zoned NAQCs are built to
run~\cite{bluvstein2024logical_proc,xu2024constantoverhead,coniq2025}:
syndrome extraction re-touches the same data qubits every round, yet
the Hadamard sandwiches around X-stabilizer ancillas (the pair of $H$
gates flanking their CZ couplings) hide this reuse structure from any
compiler that preserves the input layer order.
What is missing is a compilation pass that reorders two-qubit gates
\emph{across} layers before the movement plan is fixed.

We present \soll\ (\textbf{C}ommunication-\textbf{A}ware Circuit \textbf{CO}-design Compiler), an open-source
framework that treats two-qubit gates as \emph{logical communication
events} movable across the layers of the gate dependency graph (DAG).
Under a hardware-calibrated cost function, it co-designs this
cross-layer scheduling with the zoned movement plan. Many entangling
gates can be commuted past intervening single-qubit operations either
freely or at the cost of a small Pauli correction. Pulling such gates earlier
directly shrinks the two-qubit depth $D_{2q}$ that all downstream
zoned compilers consume. \soll\ thus composes with rather than
replaces ZAC-style reuse and PowerMove-style power optimization.
This paper makes four contributions:

\begin{itemize}[leftmargin=*]
\item \textbf{A cross-layer communication model and optimizer.} We
formalize two-qubit gates as communication events movable across
DAG layers via a closed library of \emph{fourteen} ZX-calculus
rewrites, driven by an
$O(K|V|^2)$ optimizer whose Score is \emph{lex-prioritized} on the
two-qubit depth $D_{2q}$ and whose lookahead simplification exposes rewrite cascades to the cost
function (\cref{sec:formulation,sec:solutions}). Every rewrite is
unitary-equivalent up to a global phase (Theorem~\ref{thm:sound}).
\item \textbf{A zoned movement backend.} The backend adds multistep
atom reuse, interaction-aware initial placement, and Hungarian
pair-slot assignment on top of the standard zoned movement model,
consuming the reduced $D_{2q}$ that the optimizer produces
(\cref{ssec:sol:zone}).
\item \textbf{A QEC frontend.} It emits distance-$d$ repetition and
$d{=}3$ rotated surface-code syndrome rounds on the standard NESW
schedule (each ancilla couples its north, east, south, and west data
qubits in turn)~\cite{Fowler2012surface,gidney2021stim}, the workload
whose Hadamard-sandwich reuse structure the communication pass
restores (\cref{ssec:sol:qec}).
\item \textbf{An open implementation and empirical evaluation.} We
implement \soll\ in Python (MIT license, with the source available
online) and evaluate it on \evalN\
QASMBench circuits against five baselines, including a ZAC-style
single-step-reuse baseline, qiskit L3(Optimization Level = 3), tket, and pyzx. Every published zoned
compiler~\cite{reuse2025,powermove2024,zap2024,ids2025} builds one
Rydberg stage per \emph{input} two-qubit layer, so the input-order
$D_{2q}$ is an \emph{in-layer floor} that they all share before their
orthogonal placement and reuse passes. Reducing this floor is
therefore additive to whatever those backends save downstream. On
\evalN\ QASMBench circuits it improves \evalWINS\ with no
regressions over the in-layer floor (\evalGEO\% geometric-mean) and removes
$\mathbf{4\times}$ more aggregate stages than qiskit L3 ($539$ vs.\
$132$); against a ZAC-style single-step-reuse baseline it cuts atom
movement by up to $95.7\%$ under a shared cost model
(\cref{sec:evaluation}).
\end{itemize}

\section{Background and Related Work}
\label{sec:background}

\subsection{Layered Scheduling and Quantum Compilation}
\label{ssec:bg:qi}

A quantum circuit is a sequence of unitaries from a native gate set,
and universality needs arbitrary single-qubit rotations plus one
entangling gate (CZ or CNOT). Two gates are \emph{independent} iff
their qubit supports are disjoint, and the ASAP schedule places each
gate at the earliest layer its data dependencies allow. The depth $D$
is the layer count, and the \emph{two-qubit depth} $D_{2q}$ counts only
layers with a two-qubit gate~\cite{nam2018automated}. On NAQCs $D_{2q}$
converts directly to the Rydberg-stage count, making it the central
metric. Modern toolchains (Qiskit~\cite{Qiskit2023}, tket~\cite{tket2021},
BQSKit~\cite{bqskit2021}) and circuit-level optimizers (SABRE
routing~\cite{li2019tackling}, noise-aware
scheduling~\cite{Murali2020scheduling}, phase-polynomial
synthesis~\cite{nam2018automated}, ZX-calculus
rewriting~\cite{kissinger2019pyzx,duncan2020graphtheoretic},
superoptimizers~\cite{xu2023quartz}) are the closest classical analog
of our communication pass, but their cost models do not see AOD
travel, transfer events, or zone-boundary fidelity.

\begin{figure}[h]
    \centering
    \includegraphics[width=0.4\textwidth]{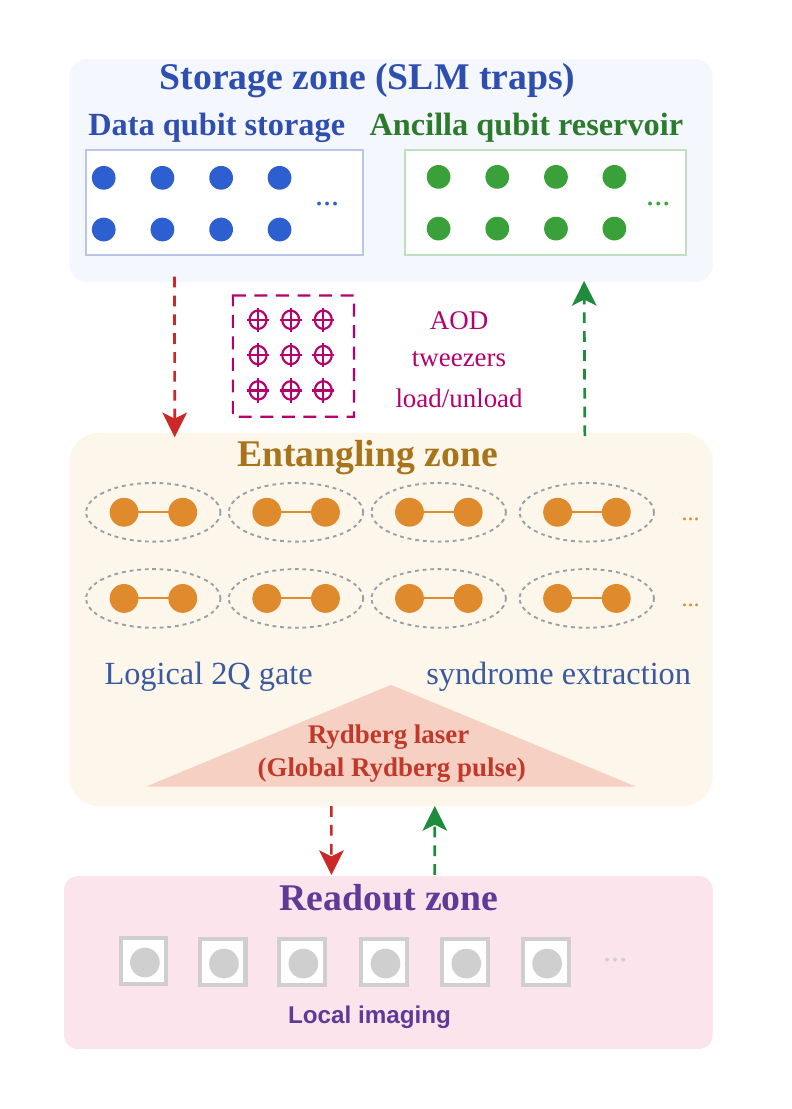}
    \caption{Zoned neutral-atom architecture targeted by \soll,
    following the logical-processor layout~\cite{bluvstein2024logical_proc}. The \emph{storage zone} holds
    data qubits and the ancilla reservoir in static SLM traps (solid
    circles), mobile AOD tweezers (crosshairs) carry atoms to the
    $\lfloor n/2\rfloor$ pair-sites of the \emph{entanglement zone},
    where one global Rydberg pulse drives all two-qubit gates, and the
    \emph{readout zone} performs local imaging for mid-circuit
    measurement.}
    \label{fig:arch}
\end{figure}

\subsection{Neutral-Atom and Zoned Architectures}
\label{ssec:bg:naqc}

Neutral atoms ($^{87}$Rb or $^{171}$Yb) encode a qubit in two
long-lived ground states held in far-detuned optical
tweezers~\cite{nareview2024,bluvstein2024logical_proc}. A spatial light
modulator (SLM) shapes one beam into a \emph{static} trap array (the
storage sites and entanglement-zone pair-sites), while acousto-optic
deflectors (AODs) steer a second beam into \emph{mobile} tweezers that
realize long-range connectivity by physically transporting
atoms~\cite{Blumel2021transport}. A movement
has three legs: pickup, translation at velocity $v$, and release, each SLM$\leftrightarrow$AOD handoff counting as one \emph{transfer
event}. Two-qubit gates use Rydberg excitation, where a global laser
pulse promotes paired atoms to a highly excited state whose
dipole-dipole interaction inside the blockade radius $R_b$ realizes the
controlled-$Z$ phase~\cite{evered2023high,stein2026multitarget}, while the single-qubit
$u_1,u_2,u_3$ rotations are driven by focused local beams. On
QuEra-class hardware~\cite{reuse2025,powermove2024,enola2024} a
Rydberg pulse takes $\tau_R\!=\!0.36\,\mu$s, a single-qubit gate
$\tau_{1q}\!=\!0.52\,\mu$s, and each transfer
$\tau_{\mathrm{tr}}\!=\!15\,\mu$s plus AOD travel, so a transfer costs
roughly $42\times$ a Rydberg pulse and dominates the time budget.

Monolithic NAQCs dephase idle qubits with global Rydberg
pulses~\cite{reuse2025,geyser2022,tetris2023}, so zoned NAQCs split
storage from
entanglement~\cite{bluvstein2024logical_proc,evered2023high}. The standard
zoned cycle builds one Rydberg stage per input two-qubit layer: it
pairs that layer's gates, pulls each pair into an entanglement-zone
slot with an
AOD~\cite{reuse2025,NArouter2022,DasAtom2024,Blumel2021transport},
fires one global pulse~\cite{evered2023high}, and returns each atom to
storage unless reused. \Cref{fig:arch} shows the abstraction \soll\
targets.

Movement-aware compilers add atom rearrangement as a primitive
(\textsc{OLSQ-DPQA}~\cite{olsq_dpqa2024},
\textsc{Atomique}~\cite{atomique2024},
\textsc{Q-Pilot}~\cite{qpilot2024},
\textsc{Enola}~\cite{enola2024}; \cref{tab:rel-compare}). Zoned compilers add the storage/entanglement
split and progressively refine reuse and movement, from
\textsc{NALAC}~\cite{NArouter2022} and \textsc{ZAC}~\cite{reuse2025}
through \textsc{PowerMove}~\cite{powermove2024},
\textsc{ZAP}~\cite{zap2024}, routing-aware placement~\cite{DasAtom2024},
and \textsc{IDS}~\cite{ids2025} (\cref{tab:rel-compare}). All of them fix
the two-qubit dependency layering of the input and never commute a
two-qubit gate past a single-qubit operation or rewrite the circuit to
expose new parallelism, which is exactly the freedom \soll\ adds.

\begin{table}[t]
\centering
\caption{Comparison of NAQC compilation frameworks. Only \soll\ adds
cross-layer two-qubit reordering and a QEC frontend on top of the
shared movement and reuse machinery.}
\label{tab:rel-compare}
\resizebox{\columnwidth}{!}{%
\begin{tabular}{@{}lcccc@{}}
\toprule
& Move & Reuse & Cross-layer & QEC\\
& opt. & policy & 2q reorder & FE\\
\midrule
OLSQ-DPQA\cite{olsq_dpqa2024} & \checkmark & \texttimes & \texttimes & \texttimes\\
Atomique\cite{atomique2024}   & \checkmark & \texttimes & \texttimes & \texttimes\\
Enola\cite{enola2024}         & \checkmark & \texttimes & \texttimes & \texttimes\\
ZAC\cite{reuse2025}            & \checkmark & 1-step & \texttimes & \texttimes\\
PowerMove\cite{powermove2024}  & \checkmark & \texttimes & \texttimes & \texttimes\\
ZAP\cite{zap2024}              & \checkmark & dynamic & \texttimes & \texttimes\\
IDS\cite{ids2025}              & \checkmark & 1-step & \texttimes & \texttimes\\
\midrule
\textbf{\soll} & \checkmark & multistep & \checkmark & \checkmark\\
\bottomrule
\end{tabular}%
}
\end{table}

\subsection{NAQC QEC Compilation}
\label{ssec:bg:qec}

A distance-$d$ repetition code uses $d$ data and $d{-}1$ ancilla qubits
with two CX gates per ancilla per round, isolating the clean reuse
pattern of QEC~\cite{Fowler2012surface,reuse2025,stein2026film}. The $d{=}3$
rotated surface code~\cite{Fowler2012surface,kan2026logical} is the canonical
fault-tolerant memory (9 data $+$ 8 ancilla qubits, each ancilla
measuring an $XXXX$ or $ZZZZ$ stabilizer via four NESW couplings per
round), where syndrome extraction interleaves NESW steps with Hadamard
sandwiches around X-stabilizer ancillas. Adjacent steps share many data
qubits, so an aggressive reuse window keeps those atoms in-zone
across step boundaries~\cite{xu2024constantoverhead,coniq2025}.
Dedicated QEC tools~\cite{harkness2026ftcircuitbench} (Stim~\cite{gidney2021stim},
\textsc{OpenSurgery}~\cite{opensurgery2023}) generate these circuits
but do not optimize their movement against a zoned NAQC. The
Hadamard sandwich hides the reuse structure from state-of-the-art
zoned compilers~\cite{reuse2025,powermove2024,zap2024}, and \soll's
communication pass restores that structure.

\section{Problem Formulation}
\label{sec:formulation}

\subsection{Circuit Model}
\label{ssec:form:circuit}

A circuit $\mathcal{C}=(n,V,E)$ has $n$ qubits and an ordered gate
list $V=(g_1,\ldots,g_T)$ over the native basis
$\{\mathrm{cz},\mathrm{u1},\mathrm{u2},\mathrm{u3}\}$~\cite{Qiskit2023}.
The ASAP layered schedule partitions $V$ into $L_1,\ldots,L_D$ with
each $L_\ell$ a maximal disjoint set. Depth $D$ and two-qubit depth
$D_{2q}$ are the primary metrics, with $D_{2q}$ converting directly
to Rydberg-stage count.

\subsection{Rewrite Library}
\label{ssec:form:move}

\begin{figure}[t]
\centering
\includegraphics[width=0.95\columnwidth]{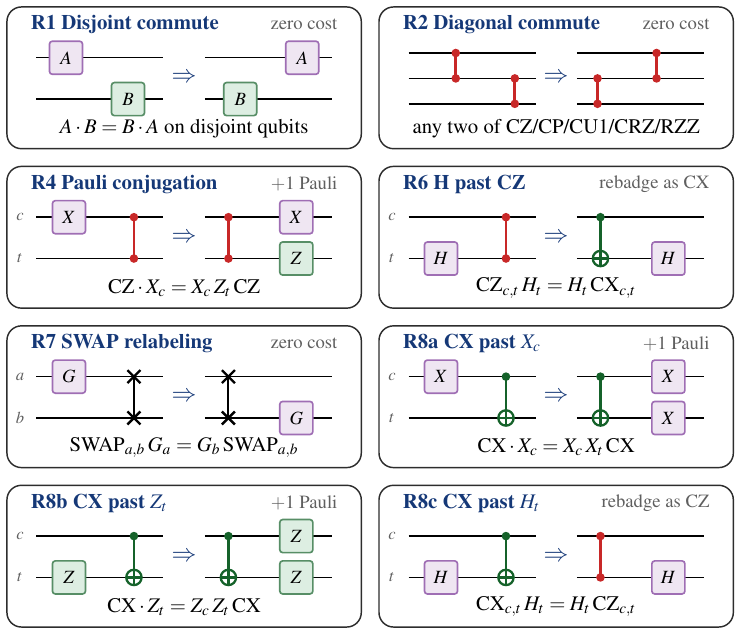}
\caption{Movement rules of the \soll\ library as before/after
circuit rewrites in the ZX-calculus
style~\cite{kissinger2019pyzx,duncan2020graphtheoretic} (R3 and R5 are omitted for space, R3 handles diagonal commutation, and R5 handles the corresponding Pauli-conjugation cases). Throughout, $c$ and $t$
denote the control and target wires of the CZ/CX gate, as the Pauli
and Hadamard corrections fall on a specific endpoint (for example R4
sends $X_c$ to $X_c Z_t$ and R6 places the $H$ on $t$), whereas $a$
and $b$ label the two interchangeable qubits exchanged by the SWAP in
R7.}
\label{fig:rules}
\end{figure}

\soll\ uses a closed library of fourteen ZX-calculus
rewrites~\cite{duncan2020graphtheoretic,kissinger2019pyzx,wetering2020zxcalculus}
over the extended native basis
$\{\mathrm{cz},\mathrm{cx},\mathrm{cp},\mathrm{cu1},\mathrm{crz},
\mathrm{rzz},\mathrm{swap},\mathrm{u1},\mathrm{u2},\mathrm{u3}\}$, in
two groups by where in the pipeline they fire: eight movement rules
R1--R8 (the R8a/b/c CX-movement variants counted as one family) and
six simplification rules R9--R14 (\cref{fig:rules}). The single objective is to \textbf{minimize the
number of disjoint two-qubit layers $D_{2q}$} (the Rydberg-stage
count on a zoned NAQC). Every other term in the Score is a
tiebreaker.

\paragraph{Movement rules (R1--R8)}
A \emph{movement} $(g_i,\ell^\star)$ relocates a two-qubit gate $g_i$
to an earlier ASAP layer by repeatedly swapping it left, each swap
matching one rule (\cref{fig:rules}). \textbf{R1} is the disjoint
commute and \textbf{R2} the diagonal-2q commute, where any two of
$\{\mathrm{cz},\mathrm{cp},\mathrm{cu1},\mathrm{crz},\mathrm{rzz}\}$
mutually commute as simultaneously diagonal gates (both zero cost).
\textbf{R3} commutes Z-class gates ($R_z,U_1,Z,S,T$) through a
diagonal-2q endpoint for free. \textbf{R4}/\textbf{R5} conjugate
$X$/$Y$/$R_{x,y}(\pm\pi)$ across CZ at one added Pauli. \textbf{R6} is
the Hadamard sandwich
$\mathrm{CZ}_{c,t}H_t{=}H_t\,\mathrm{CX}_{c,t}$ (CZ rebadged as CX,
both one Rydberg
stage~\cite{evered2023high,bluvstein2024logical_proc}). \textbf{R7}
is SWAP relabeling (zero cost), and \textbf{R8} is the CX-movement
family ($X_c$/$Z_t$ at one Pauli, $X_t$/$Z_c$ free, and
$\mathrm{CX}\,H_t{=}H_t\,\mathrm{CZ}$). Arbitrary $R_x/R_y$ on a CZ
endpoint are rejected, and
$N_{1q}^{\mathrm{add}},N_{2q}^{\mathrm{add}}$ count added
corrections.

\paragraph{Simplification rules (R9--R14)}
These run as a fixpoint pre-pass, and again as a lookahead inside
the scorer (so R4/R6 cascades become visible to the cost function).
\textbf{R9/R10}~are spider fusion,
$R_z(\alpha)R_z(\beta){=}R_z(\alpha{+}\beta)$ and the $R_x$ dual
(drop on $\equiv 0\!\!\pmod{2\pi}$).
\textbf{R11}~is $H{\cdot}H{=}I$.
\textbf{R12}~is the color change
$H{\cdot}R_z(\alpha){\cdot}H{=}R_x(\alpha)$ and dually.
\textbf{R13}~is $\mathrm{CZ}{\cdot}\mathrm{CZ}{=}I$.
\textbf{R14}~is extended phase fusion / involution for the rest of
the diagonal-2q family
($\mathrm{CP}/\mathrm{CU1}/\mathrm{CRZ}/\mathrm{RZZ}$ add their
angles, and $\mathrm{CX}{\cdot}\mathrm{CX}{=}\mathrm{SWAP}\cdot
\mathrm{SWAP}{=}I$). R9--R14 are unconditionally accepted (each
firing strictly decreases gate count) and shrink the circuit so the
movement pass sees fewer dependencies and more disjoint pairs to
pack.

\begin{figure*}[t]
\centering
\includegraphics[width=0.95\textwidth]{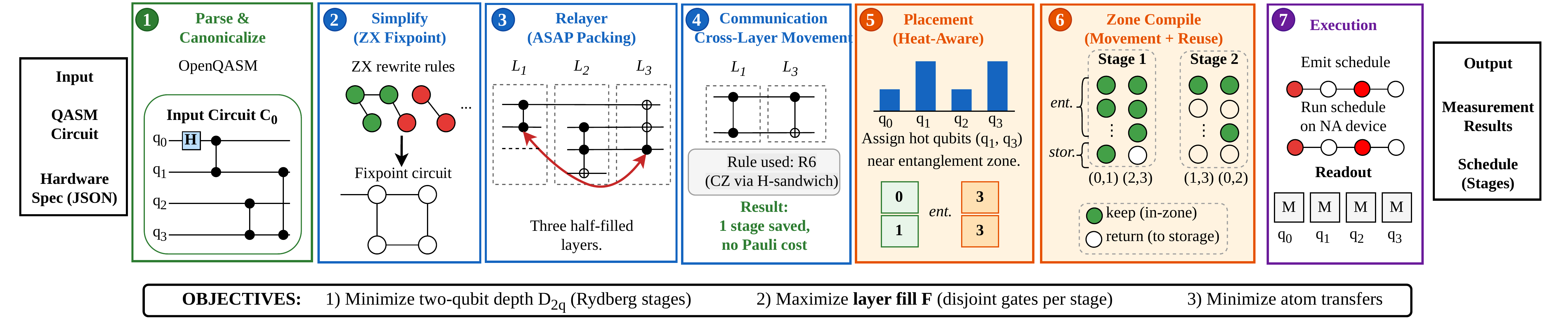}
\caption{The \soll\ system, illustrated end-to-end on the worked
    example $\mathcal{C}_0$ of \cref{sec:formulation}. The seven-stage
    pipeline runs from the QASM front-end (\textbf{1}~parse and
    canonicalize, \textbf{2}~ZX simplify, \textbf{3}~ASAP relayer)
    through the communication-aware optimizer of this paper
    (\textbf{4}~cross-layer movement), into the zoned backend
    (\textbf{5}~heat-aware placement, \textbf{6}~zone compile with
    movement and reuse) and \textbf{7}~execution. Here R6 followed by disjoint-gate repacking reduces $D_{2q}$ from $3$ to $2$ at no Pauli cost and the backend lowers the optimized circuit to a two-stage, eight-transfer schedule. The cross-layer move thus removes one full Rydberg
    stage that every input-order zoned backend would retain.}
    \label{fig:system}
\end{figure*}

\paragraph{Worked examples}
On $\mathcal{C}_0$ (ASAP $D_{2q}{=}3$, \cref{fig:system}), R6 then R1
save one Rydberg stage at zero gate cost. A second case, \emph{Case A}
$[\mathrm{CZ},X,\mathrm{CZ}]\!\to\![Z,X]$ via R4 then R13, collapses
$D_{2q}\!:\!2\!\to\!0$ and is visible only to the lookahead scorer
(\cref{ssec:sol:opt}).

\begin{theorem}[Soundness]
\label{thm:sound}
For any circuit $\mathcal{C}$, any sequence of R1--R14 rewrites
yields $\mathcal{C}'$ with
$U(\mathcal{C}')=e^{i\varphi}U(\mathcal{C})$ for some global phase
$\varphi$.
\end{theorem}

\begin{proof}[Proof sketch]
R1, R2, R11, R13, and the involutions inside R14 are exact algebraic
identities. R3 follows from the simultaneous diagonality of the
diagonal-2q family. R4/R5 follow from
$\mathrm{CZ}\!\cdot\!X_c=X_c\,Z_t\,\mathrm{CZ}$, and R6 follows from
the color rule~\cite{duncan2020graphtheoretic}. R7 and R8 follow
from the SWAP-relabeling and standard CX commutation relations.
R9, R10, and the phase-fusion entries of R14 are spider-fusion
identities~\cite{wetering2020zxcalculus}, and R12 is the
color-change rule~\cite{duncan2020graphtheoretic}. Composition
preserves equivalence up to phase.
\end{proof}

\subsection{Cost Function}
\label{ssec:form:cost}

We score a move by how much it improves one global objective over the
whole circuit, not by a local gate count. For a circuit $\mathcal{C}$ let
\begin{equation}
J(\mathcal{C}) = \alpha\,D_{2q}(\mathcal{C}) - \varepsilon\,F(\mathcal{C})
  + \beta\,N_{2q}(\mathcal{C})
  + \gamma\,N_{1q}(\mathcal{C}),
\label{eq:objective}
\end{equation}
with $D_{2q}$ the Rydberg-stage count and
$F{=}\sum_\ell\min(|L_\ell^{2q}|,\lfloor n/2\rfloor)$ the layer fill.
Taking $\alpha\!\gg\!\beta,\gamma,\varepsilon$ makes $J$ lexicographic in
$D_{2q}$, the rest breaking ties only at fixed $D_{2q}$.

A move is scored after its simplification closure, not in isolation.
With $m_{g\to\ell}$ the cross-layer pull (R1--R8) and $\sigma$ the
R9--R14 fixpoint, the score is the objective gain of the
moved-and-simplified circuit,

\begin{equation}
\begin{split}
\textsc{Score}(m\mid\mathcal{C}) &= J(\mathcal{C})
  - J\!\big(\sigma(m(\mathcal{C}))\big)\\
  &= \alpha\Delta D_{2q} + \varepsilon\Delta F
  - \beta N_{2q}^{\mathrm{add}} - \gamma N_{1q}^{\mathrm{add}},
\end{split}
\label{eq:score}
\end{equation}
each $\Delta$ taken between $\mathcal{C}$ and $\sigma(m(\mathcal{C}))$.
The closure $\sigma$ exposes the cascades: an R4 or R6 correction pays
off only once R13/R11 cancels the pair it reveals, so the bare move
would score negative and be rejected.

The optimizer is greedy descent on $J$, applying the best improving move
$m^\star{=}\arg\max_m\textsc{Score}(m\mid\mathcal{C}_t)$ and re-simplifying
($\mathcal{C}_{t+1}{=}\sigma(m^\star(\mathcal{C}_t))$) until no
$\textsc{Score}{>}0$ move remains. Each accepted move strictly lowers the
bounded $J$, so it converges to a local optimum in $O(K|V|^2)$ over $K$
sweeps. The defaults
$(\alpha,\beta,\gamma,\varepsilon){=}(10^{3},2,0.1,1)$ price gates
by fidelity through $\beta,\gamma$ (a two-qubit gate costs
$\sim\!20\times$ a one-qubit gate~\cite{evered2023high,reuse2025}),
while qubit reuse is realized directly by the Phase-2 window $w$
(\cref{ssec:sol:opt}) rather than by a cost term.

We scope this guarantee deliberately: greedy descent monotonically
decreases the bounded objective $J$ and terminates at a \emph{local}
optimum, so \soll\ claims no global optimality. The bounded-depth
lookahead makes the Score non-myopic for the R4$\to$R13 and
R6$\to$R11 cascades that dominate our workloads but may miss longer
chains. Soundness (Theorem~\ref{thm:sound}) is unaffected, as every
accepted move is unitary-equivalent regardless.

\subsection{Zoned Movement Model and End-to-End Objective}
\label{ssec:form:movement}

Given a final circuit $\mathcal{C}^*$, the zone compiler materializes
each two-qubit layer $L_\ell^{2q}$ as a Rydberg \emph{stage} via (i)
a pair-slot assignment $\pi_\ell$ minimizing total Euclidean travel
(round-robin, nearest, or
Hungarian~\cite{olsq_dpqa2024,enola2024,DasAtom2024}), (ii) a stage
time $t_\ell=\max_k[\max(t_a^{\mathrm{in}},t_b^{\mathrm{in}})+\tau_R+
\max(t_a^{\mathrm{out}},t_b^{\mathrm{out}})]$ accounting for AOD
travel and per-boundary transfer
cost~\cite{reuse2025,powermove2024}, and (iii) a state update
where a qubit is \emph{kept} in-zone iff its next active stage occurs
within $w$ stages and slot capacity
permits~\cite{reuse2025,zap2024}. Given hardware spec
$\mathcal{H}$, weights $(\alpha,\beta,\gamma,\varepsilon)$,
and reuse window $w$, \soll\ seeks $(\mathcal{C}^*,P^*,w^*)$ that
minimize the schedule time $T$ while maximizing the end-to-end
fidelity $\mathcal{F}$,
\begin{equation}
T = \sum_\ell t_\ell^{\mathrm{stage}},\quad
\mathcal{F} = f_{2q}^{N_{2q}}\cdot f_{1q}^{N_{1q}}\cdot
    f_{\mathrm{tr}}^{N_{\mathrm{transfer}}},
\label{eq:total}
\end{equation}
subject to $U(\mathcal{C}^*)=U(\mathcal{C}_0)$
(Theorem~\ref{thm:sound}) and slot-capacity constraints. The
optimization decomposes into the communication, placement, and zoned
movement passes of \cref{sec:solutions}, mirroring Enola's
factoring~\cite{enola2024} while adding a new axis.

\section{The \soll\ System}
\label{sec:solutions}

\soll\ is implemented as a single open-source Python package
($\sim\!3{,}500$ source lines including tests) on top of the
scheduling/placement/routing factoring of Enola~\cite{enola2024} and
Atomique~\cite{atomique2024}, adding the cross-layer communication
pass formalized in \cref{sec:formulation}.

\subsection{Pipeline Overview}
\label{ssec:sol:overview}

Given an input QASM file and a hardware-spec JSON, \soll\ executes the
seven stages of \cref{fig:system}: parse, ZX-simplify, ASAP-relayer,
and the communication optimizer frontend (\cref{ssec:sol:opt}), then
interaction-aware placement~\cite{DasAtom2024}, zone compile with
per-stage movement and
reuse~\cite{olsq_dpqa2024,enola2024,reuse2025,zap2024}, and
execution. Before emission every schedule passes the unitary verifier
of \cref{ssec:sol:place} (dense equivalence for $n{\le}10$, Stim
stabilizer checks above).

\subsection{Communication Pass: Gate Movement and Qubit Reuse}
\label{ssec:sol:opt}

The optimizer (\cref{alg:opt}) minimizes the two-qubit depth
$D_{2q}$ and maximizes the disjoint gates packed into each surviving
layer (the fill $F$, capped at $\lfloor n/2\rfloor$).
\textsc{Simplify} (R9--R14) shrinks the circuit and \textsc{Relayer}
packs every ready disjoint gate into the earliest layer via R1.
Phase~1 then moves gates \emph{across} layers one crossing at a time:
each two-qubit gate $g$, latest layer first, is walked left past each
neighbor $p$, where R1/R2/R3/R7 swap for free, R4/R5/R8 add one
Pauli correction, R6 rebadges CZ as CX, and any unmatched neighbor
rejects that destination (line~6).

Each reachable destination is scored with \cref{eq:score} after a
lookahead \textsc{Simplify} that keeps the cascades (R4$\to$R13,
R6$\to$R11) visible (lines~7--8). The lex weight
$\alpha\!\gg\!\beta,\gamma$ accepts any stage-saving move despite
corrections (line~9), $\beta,\gamma$ veto gate-adding moves that save
no stage, and $\varepsilon\Delta F$ keeps packing when
$\Delta D_{2q}{=}0$.
Phase~2 folds qubit reuse into the same loop. As layers materialize
into Rydberg stages, a qubit whose next gate fires within the window
$w$ stays in the entanglement zone for one intra-zone hop instead of
an unload$+$reload round trip (line~14), with capacity-aware eviction
returning farthest-next-use qubits first on overflow (line~16).
This window realizes reuse directly, without a dedicated cost term.
Each sweep is $O(|V|^2)$
(lookahead capped at $|V|{\le}200$) and Phase~1 stops after $K$
sweeps when no positive-Score move remains, for $O(K|V|^2)$ overall.

\begin{algorithm}[t]
\caption{\soll\: gate movement and qubit reuse.}
\label{alg:opt}
\begin{algorithmic}[1]
\Require circuit $\mathcal{C}_0$, weights $(\alpha,\beta,\gamma,\varepsilon)$, reuse window $w$
\Ensure fewest two-qubit layers $D_{2q}$, most disjoint gates per layer $F$
\State $\mathcal{C} \gets$ \textsc{Relayer}(\textsc{Simplify}($\mathcal{C}_0$)) \Comment{R9--R14 shrink, R1 packs layers to $\lfloor n/2\rfloor$}
\Repeat \Comment{Phase 1: cross-layer gate movement}
  \ForAll{2q gate $g$, latest layer first}
    \For{destination layer $\ell < \mathrm{layer}(g)$}
      \ForAll{gate $p$ between $\ell$ and $g$, right to left}
        \State swap $g$ past $p$: R1/R2/R3/R7 free, R4/R5/R8 $+$Pauli, R6 rebadge, else reject $\ell$
      \EndFor
      \State $\mathcal{C}_\ell \gets$ \textsc{Simplify} of the moved circuit
      \State $s_\ell \gets \alpha\Delta D_{2q} + \varepsilon\Delta F - \beta N_{2q}^{\mathrm{add}} - \gamma N_{1q}^{\mathrm{add}}$
    \EndFor
    \If{$\max_\ell s_\ell > 0$} \Comment{trade-off: a saved layer outweighs added gates}
      \State $\mathcal{C} \gets$ best $\mathcal{C}_\ell$, restart sweep
    \EndIf
  \EndFor
\Until{no positive-Score move remains}
\ForAll{stage $i$ of $\mathcal{C}$, active qubit $q$} \Comment{Phase 2: reuse during stage construction}
  \If{$q$ fires again within $w$ stages \textbf{and} a slot is free}
    \State keep $q$ in the entanglement zone \Comment{intra-zone hop}
    \Else ~return $q$ to storage \Comment{evict farthest next use first}
  \EndIf
\EndFor
\State \Return Rydberg stages with kept atoms
\end{algorithmic}
\end{algorithm}

\begin{figure*}[h]
\centering
\begin{subfigure}[b]{0.3\textwidth}
    \centering
    \includegraphics[width=\textwidth]{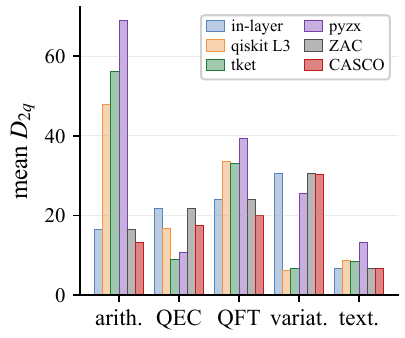}
    \caption{}
    \label{fig:eval:a}
\end{subfigure}
\hfill
\begin{subfigure}[b]{0.3\textwidth}
    \centering
    \includegraphics[width=\textwidth]{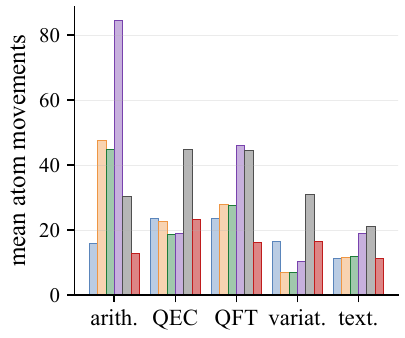}
    \caption{}
    \label{fig:eval:b}
\end{subfigure}
\hfill
\begin{subfigure}[b]{0.3\textwidth}
    \centering
    \includegraphics[width=\textwidth]{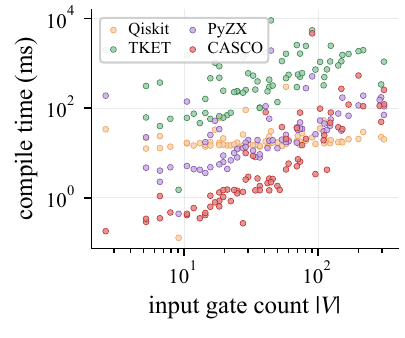}
    \caption{}
    \label{fig:eval:c}
\end{subfigure}
\caption{QASMBench evaluation against the \texttt{in-layer} floor that
ZAC/PowerMove/ZAP/IDS~\cite{reuse2025,powermove2024,zap2024,ids2025}
match, qiskit~L3~\cite{Qiskit2023},
tket~\cite{tket2021}, and pyzx~\cite{kissinger2019pyzx}, versus \soll.
\textbf{(a)}~Mean $D_{2q}$ by circuit type: ZAC reorders nothing across
layers and therefore ties the in-layer floor, while external compilers
inflate arithmetic $2.9$--$4.2\times$. \textbf{(b)}~Mean atom movements
under the same zoned backend ($w{=}4$): the ZAC baseline pays
$\sim\!1.9\times$ the floor's movement under its single-step reuse,
whereas \soll's multistep-reuse backend roughly halves movement.
\textbf{(c)}~Compile runtime vs circuit size.}
\label{fig:eval}
\end{figure*}

\subsection{Zoned Backend}
\label{ssec:sol:zone}

The zoned backend lowers the optimized circuit onto a concrete zoned
architecture loaded from a ZAC-compatible hardware
specification~\cite{reuse2025} or synthesized as a default layout.
It then walks the optimized circuit's two-qubit
layers and runs a placement strategy: \textbf{round-robin}
(baseline), \textbf{nearest} (greedy Euclidean~\cite{enola2024}), or
\textbf{Hungarian} (optimal bipartite
assignment~\cite{olsq_dpqa2024}). On the same layer schedule
($w{=}3$) these incur $16\to13\to12$ atom transfers respectively.
On top of this, the
backend supports ZAC-style single-step reuse~\cite{reuse2025},
the multistep reuse window of \cref{ssec:sol:opt}, and
interaction-aware initial placement~\cite{DasAtom2024}. The zone-compilation panel in \cref{fig:system} renders the R6 worked example of
\cref{sec:formulation} as a Rydberg-stage schedule, where cross-layer
reordering collapses three half-filled stages
$(D_{2q}{=}3,\,10\text{ transfers})$ into two saturated ones
$(D_{2q}{=}2,\,8\text{ transfers})$ and cuts atom transfers to the
per-qubit lower bound while ZAC and PowerMove inherit the input order
and cannot reach it~\cite{reuse2025,powermove2024}. The same
mechanism exposes the natural $w{=}4$ ancilla-reuse window of the NESW
surface-code schedule (\cref{ssec:eval:qec}).

\subsection{Interaction-Aware Placement and QEC Frontend}
\label{ssec:sol:place}
\label{ssec:sol:qec}

For each qubit, \emph{heat} counts the two-qubit stages in which it
appears, and qubits are assigned in decreasing-heat order to storage
slots ranked by distance to the nearest entanglement-zone
center~\cite{DasAtom2024}, cutting cumulative movement by
$10$--$20\%$ on QEC syndrome rounds at zero gate cost.

The QEC frontend emits OpenQASM for two QEC families: a
distance-$d$ repetition code ($2d{-}1$ qubits, one CX-pair per
ancilla per round) and the $d{=}3$ rotated surface-code round (17
qubits, NESW schedule~\cite{Fowler2012surface,gidney2021stim} with
Hadamard sandwiches around X-stabilizer ancillas), matching recent
below-threshold neutral-atom QEC
demonstrations~\cite{bluvstein2024logical_proc,evered2023high,nafaulttolerant2025,atomerasure2025}.

Finally, the verifier checks
$U(\mathcal{C}^*)U(\mathcal{C}_0)^\dagger$ against a global-phase
identity by dense-matrix multiplication for $n{\le}10$
(Theorem~\ref{thm:sound}) and falls back to Stim-based stabilizer
simulation~\cite{gidney2021stim} for larger Clifford-only QEC
benchmarks.

\section{Evaluation}
\label{sec:evaluation}

\subsection{Implementation, Configuration, and Metrics}
\label{ssec:eval:setup}

Hardware parameters follow QuEra-class
calibrations~\cite{evered2023high,reuse2025,powermove2024}, the
weights default to
$(\alpha,\beta,\gamma,\varepsilon){=}(10^{3},2,0.1,1)$, and qubit
reuse is realized by the backend window $w$.

\paragraph{Circuit groups}
We evaluate on two groups of circuits.
\textbf{(1)~OpenQASM circuits}: every \texttt{small} and
\texttt{medium} \textbf{QASMBench}~\cite{qasmbench2022} circuit that
loads in our QASM~2.0 frontend within $n{\le}20$ qubits and
$|V|{\le}250$ gates, yielding \evalN\ circuits across
five families: arithmetic (\texttt{adder, multiplier, shor}),
quantum Fourier transform (QFT)-style phase estimation
(\texttt{qpe, qft}), variational circuits, namely the variational
quantum eigensolver (VQE) and the quantum approximate optimization
algorithm (QAOA) (\texttt{vqe, qaoa}), textbook primitives
(\texttt{bell, ghz}), and the
small \texttt{qec\_*} codes.
\textbf{(2)~QEC circuits}: syndrome rounds emitted by our QEC
frontend, namely the distance-$d$ repetition code
($d\!\in\!\{3,5,7,9,11\}$, $2d{-}1{=}5$ to $21$ qubits, $D_{2q}{=}4$ to
$20$) and the $d{=}3$ rotated surface code ($17$ qubits,
$\{1,\dots,4\}$ rounds, $D_{2q}{=}7$ to $31$).
\paragraph{Methods}
Six methods run on the same zoned scheduling model.
\textbf{(i)~\texttt{in-layer}} greedily packs disjoint two-qubit gates
\emph{inside the input layer order} via R1 only. It reproduces the
input-order $D_{2q}$ on every circuit and is the floor that every
published zoned
compiler~\cite{reuse2025,powermove2024,zap2024,ids2025} matches
before its placement and reuse passes.
\textbf{(ii)~qiskit~L3} runs \texttt{qiskit.transpile} at level~3, the
industry-standard general-purpose optimizer~\cite{Qiskit2023}.
\textbf{(iii)~tket} runs \texttt{FullPeepholeOptimise}, the strongest
platform-independent pass of \textsc{tket}~\cite{tket2021}.
\textbf{(iv)~pyzx} applies ZX-calculus \texttt{full\_reduce} with
circuit extraction~\cite{kissinger2019pyzx,duncan2020graphtheoretic},
the diagrammatic optimizer closest to our engine. Methods (ii)--(iv)
use the same extended native basis.
\textbf{(v)~ZAC-style} is a re-implementation of ZAC's single-step
reuse policy~\cite{reuse2025}: it inherits the input layer order
(matching the \texttt{in-layer} floor on $D_{2q}$) and lowers it
through our shared zoned movement model with a single-step ($w{=}1$)
reuse window, so its placement and atom-movement cost are directly
comparable to ours.
\textbf{(vi)~\soll} is the full pipeline of \cref{sec:solutions}.
Every baseline output is re-imported and remeasured by the same
$D_{2q}$ and transfer counters, isolating circuit quality from metric
choice. All \evalN\ OpenQASM circuits compile in \soll, the baselines
re-import on $69/69/70$ (qiskit/tket/pyzx), and aggregate movement
totals use the $68$-circuit subset all methods produce. Because the
ZAC/PowerMove movement backends are proprietary, we do \emph{not}
claim their absolute stage counts. Instead we compare $D_{2q}$ against
the \texttt{in-layer} floor they all match, and \emph{movement}
against the ZAC-style baseline above under our shared cost model.

\paragraph{Metrics}
We report three lower-is-better metrics: the two-qubit depth $D_{2q}$
(the Rydberg-stage count, directly comparable across all methods), the
atom transfers (AOD load/unload events under the zoned movement model
of \cref{ssec:form:movement}), and the single-core compilation
wall-clock time.

\subsection{QASMBench Results}
\label{ssec:eval:headline}

\cref{fig:eval} summarizes the QASMBench comparison. The
\texttt{in-layer} floor reproduces the input-order depth on every
circuit, and \textbf{no external compiler beats it on
aggregate}: qiskit L3, tket, and pyzx \emph{inflate} $D_{2q}$ by
$+17\%$, $+7\%$, and $+58\%$ geometric-mean as their passes decompose
\texttt{cu1}/\texttt{cp} into long \texttt{cx} chains. Head-to-head,
\soll\ removes \textbf{539} Rydberg stages relative to qiskit while
qiskit removes only $132$ relative to \soll\ (a $\mathbf{4\times}$
advantage, and $3.3\times$ and $4.1\times$ over tket and pyzx). Against
the floor, \soll\ improves on \evalWINS\,/\,\evalN\ circuits for a geometric-mean reduction of \evalGEO\%.

\paragraph{Movement vs.\ the ZAC-style baseline}
\cref{fig:eval}(b) isolates the movement axis. The ZAC-style baseline
matches the \texttt{in-layer} floor on $D_{2q}$ (it reorders nothing
across layers), but its single-step ($w{=}1$) reuse round-trips every
data atom, paying $\sim\!1.9\times$ the floor's atom movement.
\soll's multistep-reuse backend halves that at the same window across
all five circuit groups. Opening the full window widens the gap: on
the large-circuit study (\cref{ssec:eval:scale}), \soll\ cuts atom
movement by $\mathbf{95.7\%}$, transfer events by $57\%$, and movement
time by $93.8\%$ relative to the ZAC-style baseline, while raising
estimated end-to-end fidelity by $38.7\%$.

\paragraph{Per-group breakdown}
\Cref{tab:eval-family} splits the reduction by group. Arithmetic gives
the biggest OpenQASM gains
\texttt{multiplier\_n15} drops $83\%$. QFT-style drops up to $\sim\!50\%$
once R2 commutes long \texttt{cu1}/\texttt{cp} chains, and the QEC
group halves repetition-code $D_{2q}$ at every distance. The external
wins concentrate on variational workloads, where a commutation-aware
rotation peephole collapses adjacent rotations that \soll's spider
fusion does not yet cover, a natural target for block-level
re-synthesis.
The same rotation-dense variational layers also form
fidelity-based hybrid quantum-classical learning
models~\cite{stein2021qugan,stein2022quclassi}, which increasingly
run on tightly integrated hybrid quantum-classical
systems~\cite{christou2026hybridqc}.

\begin{table}[t]
\centering
\caption{$D_{2q}$ reduction over the in-layer floor, by group. The QEC
group holds the \texttt{qec\_*} benchmarks and the generated
repetition and surface-code syndrome rounds of \cref{ssec:eval:qec};
savings concentrate in the arithmetic and QEC groups.}
\label{tab:eval-family}
\resizebox{0.99\columnwidth}{!}{
\footnotesize
\setlength{\tabcolsep}{4pt}
\begin{tabular}{@{}lrrrrr@{}}
\toprule
family & circ. & qubits $n$ & $D_{2q}$ saved & mean\,\% & max\,\% \\
\midrule
\multicolumn{6}{@{}l}{\emph{OpenQASM circuits}}\\
\quad arithmetic (\texttt{adder, mult.}) & 8  & $4$--$20$ & 28 & 33.5 & 100.0 \\
\quad QFT-style (\texttt{qpe, qft})      & 8  & $4$--$9$  & 32 & 13.3 & 53.3  \\
\quad variational (\texttt{vqe, qaoa})   & 9  & $3$--$4$  &  4 &  2.8 & 25.0  \\
\quad textbook (\texttt{bell, ghz})      & 39 & $2$--$19$ &  2 &  0.6 & 22.2  \\
\midrule
\multicolumn{6}{@{}l}{\emph{QEC circuits}}\\
\quad \texttt{qec\_*} benchmarks         & 7  & $5$--$17$ & 29 & 13.1 & 26.5  \\
\quad repetition ($d{=}3$--$11$)         & 5  & $5$--$21$ & 30 & 50.0 & 50.0  \\
\quad surface-$d3$ ($R{=}1$--$4$)        & 4  & $17$      & 15 & 18.8 & 21.7  \\
\bottomrule
\end{tabular}
}
\end{table}

\paragraph{Rule firing, correctness, and runtime}R1 and R2 account for 63.0\% and 23.8\% of rule firings, while the rare R4/R6 ($<\!1\%$) reach the QEC
Hadamard-sandwich cases that commutation cannot. All $n{\le}10$ circuits
pass the dense unitary verifier up to a global phase, and compile time
tracks $O(|V|^2)$ at median \evalMedDt\ ($70/71$ under one second).

\subsection{Scaling to Large Circuits}
\label{ssec:eval:scale}

The headline corpus caps at $n{\le}20$ so the dense verifier can
certify those instances, but the optimizer scales well past that. On
the QASMBench \texttt{large} family up to $130$ qubits, against the two
baselines that also reach this size (the \texttt{in-layer} floor and
qiskit~L3, \cref{tab:eval-large}), \soll\ never regresses the floor
across the $36$ circuits with $n{>}20$ ($6$ improved, $30$ tied), and
its cross-layer arithmetic gains \emph{hold at scale}:
\texttt{adder\_n118} drops $D_{2q}$ from $74$ to $3$ ($96\%$) and
\texttt{multiplier\_n45} from $36$ to $2$ ($94\%$). qiskit~L3 instead
inflates $D_{2q}$ on $32$ of the $36$, summing to $4393$ Rydberg stages
against \soll's $1232$. The only losses are the \texttt{wstate} family
($4$ circuits), whose linear-cascade structure qiskit's rotation
peephole parallelizes but our library does not. Compile time stays
well under a second on most large circuits, though the $O(K|V|^2)$ pass
can spike to $457$\,s on a $480$-gate \texttt{ising} instance.

\begin{table}[t]
\centering
\caption{Scaling to large QASMBench circuits ($21$--$130$ qubits):
$D_{2q}$ of the in-layer floor, \soll, and qiskit~L3.}
\label{tab:eval-large}
\resizebox{0.95\columnwidth}{!}{%
\begin{tabular}{@{}lrrrr@{}}
\toprule
circuit & $n$ & in-layer & \soll & qiskit~L3 \\\midrule
\texttt{adder\_n64}      & 64  & 44  & \textbf{3}   & 182  \\
\texttt{adder\_n118}     & 118 & 74  & \textbf{3}   & 308  \\
\texttt{multiplier\_n45} & 45  & 36  & \textbf{2}   & 1263 \\
\texttt{dnn\_n51}        & 51  & 26  & \textbf{24}  & 138  \\
\texttt{bv\_n70}         & 70  & 36  & 36  & 38   \\
\texttt{ghz\_n127}       & 127 & 126 & 126 & 127  \\
\texttt{wstate\_n76}     & 76  & 150 & 150 & 78   \\
\bottomrule
\end{tabular}%
}
\end{table}

\begin{figure}
\centering
\begin{subfigure}[b]{0.24\textwidth}
    \centering
    \includegraphics[width=\textwidth]{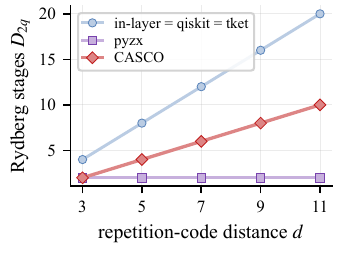}
    \caption{}
    \label{fig:eval:a}
\end{subfigure}
\hfill
\begin{subfigure}[b]{0.24\textwidth}
    \centering
    \includegraphics[width=\textwidth]{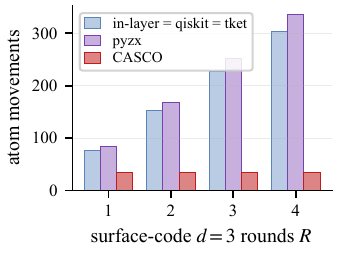}
    \caption{}
    \label{fig:eval:b}
\end{subfigure}
\hfill
\begin{subfigure}[b]{0.24\textwidth}
    \centering
    \includegraphics[width=\textwidth]{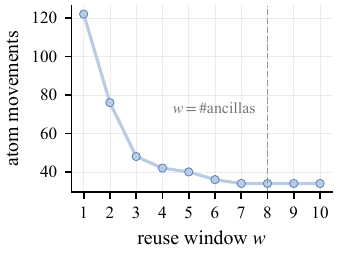}
    \caption{}
    \label{fig:eval:c}
\end{subfigure}
\hfill
\begin{subfigure}[b]{0.24\textwidth}
    \centering
    \includegraphics[width=\textwidth]{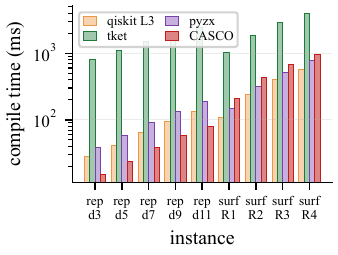}
    \caption{}
    \label{fig:eval:d}
\end{subfigure}
\caption{QEC evaluation~\cite{bluvstein2024logical_proc} versus the
\texttt{in-layer} floor, qiskit L3, tket, and pyzx (per syndrome
round). \textbf{(a)}~Stage count vs repetition distance (\soll\ halves
$D_{2q}$ to $d{-}1$). \textbf{(b)}~Movements vs surface-code rounds
(reuse holds \soll\ at $34$ while baselines grow to $304$).
\textbf{(c)}~Movements vs reuse window ($122\!\to\!34$).
\textbf{(d)}~Per-instance runtime (log scale).}
\label{fig:qec-eval}
\end{figure}

\subsection{QEC Results}
\label{ssec:eval:qec}

QEC syndrome extraction, where ancillas re-touch data qubits every
round and Hadamard sandwiches fragment the CZ schedule, is the
central zoned-NAQC workload~\cite{bluvstein2024logical_proc}. We evaluate the generated QEC
group of \cref{tab:eval-family}, the distance-$d$ repetition code and
the $d{=}3$ rotated surface code on the NESW
schedule~\cite{Fowler2012surface}. We compare \soll~with the input-order baseline and the three external compilers.

Fig.~\ref{fig:qec-eval} reports the results. \soll\ halves
repetition-code $D_{2q}$ everywhere ($d{=}11$:
$20\!\to\!10$) via the R8 CX-movement family, while qiskit and tket stay at the $2(d{-}1)$ floor. On the surface code, only
\soll's reuse-aware backend bends the movement curve, holding it
constant at $34$ as the baselines grow to $304$, at negligible runtime
($<\!1$\,s where tket needs $1$--$4$\,s per round).

\section{Conclusion}
\label{sec:conclusion}

We presented \soll, an end-to-end communication-aware compiler for
zoned NAQCs. Unlike prior
compilers~\cite{reuse2025,powermove2024,zap2024,ids2025,atomique2024,olsq_dpqa2024,enola2024},
which fix the input two-qubit dependency layering and reorder at most
mutually commuting gates, \soll\ treats two-qubit gates as logical
communication events under a \emph{lex-priority} cost on $D_{2q}$,
integrating fourteen ZX-calculus rewrites, multistep reuse,
interaction-aware placement, and a QEC frontend in one open package.
On arithmetic and QEC, the core
zoned-NAQC workloads, \soll\ eliminates every Rydberg stage on some
circuits, halves repetition-code depth, and holds surface-code
transfers constant across rounds.
Across all \evalN\ circuits it lowers the in-layer floor on
\evalWINS\ with no regressions (\evalGEO\% geometric-mean) and saves
$4\times$ more aggregate stages than qiskit L3 ($539$ vs.\ $132$).

The broader lesson is that the two-qubit depth a zoned backend
inherits is not fixed by the input circuit: \soll\ reduces it
upstream, so its gains compound with whatever those backends save
downstream.
Future work will add commutation-aware rotation fusion (to close the
variational gap) and block-level
re-synthesis~\cite{nam2018automated,xu2023quartz}, and jointly
optimize with lattice-surgery and parallel-AOD
scheduling~\cite{opensurgery2023,coniq2025,zap2024,kan2025sparo,stein2026s2par}.

\bibliographystyle{IEEEtran}
\bibliography{references,previous-refs}

\end{document}